\documentclass[aip,reprint,12pt,onecolumn,a4paper,longbibliography,groupedaddress,tightenlines,floatfix]{revtex4-2}

\usepackage{graphicx}
\usepackage{microtype}
\usepackage{amsmath}
\usepackage[T1]{fontenc}
\usepackage{newtxtext,newtxmath}

\usepackage{xcolor}
\definecolor{linkblue}{RGB}{0,90,100}
\usepackage[colorlinks=true, citecolor=linkblue, urlcolor=linkblue, linkcolor=black]{hyperref}
\hypersetup{pdftitle={Image learning with exponentially fewer probabilistic bits than pixels}}

\makeatletter\def\place@bibnumber#1{#1.\ }\makeatother

\newcommand{\kl}[2]{D\mathopen{}\left(#1 \,\|\,  #2\right)\mathclose{}}
\newcommand{\aver}[2][]{\mathopen{}\left\langle#2\right\rangle_{#1}\mathclose{}}

\begin{document}

\title{Image learning with exponentially fewer probabilistic bits than pixels}

\author{Travis Wanless}
\affiliation{Center for Optical Materials Science and Engineering Technologies (COMSET), Clemson University, Clemson, SC 29634, USA}
\affiliation{Department of Materials Science and Engineering, Clemson University, Clemson, SC 29634, USA}

\author{Yuriy Bandera}
\affiliation{Center for Optical Materials Science and Engineering Technologies (COMSET), Clemson University, Clemson, SC 29634, USA}
\affiliation{Department of Materials Science and Engineering, Clemson University, Clemson, SC 29634, USA}

\author{Stephen H. Foulger}
\email[Corresponding author: ]{foulger@clemson.edu}
\affiliation{Center for Optical Materials Science and Engineering Technologies (COMSET), Clemson University, Clemson, SC 29634, USA}
\affiliation{Department of Materials Science and Engineering, Clemson University, Clemson, SC 29634, USA}
\affiliation{Department of Bioengineering, Clemson University, Clemson, SC 29634, USA}

\author{Lubomir Kostal}
\email[Corresponding author: ]{lubomir.kostal@fgu.cas.cz}
\affiliation{Institute of Physiology, Computational Neuroscience Group, Czech Academy of Sciences, 142 00 Prague 4, Czech Republic}

\begin{abstract}
Networks of probabilistic bits (p-bits), stochastic binary units with a logistic response to their
input\cite{r:camsari17prx},
sample the Boltzmann distribution set by their biases and couplings\cite{r:ackley85,r:geman84}.
Hardware p-bit networks have learned such distributions from data\cite{r:kaiser22}.
Image classifiers built from p-bits, however, have used one p-bit per pixel
and have been tested on black-and-white images of handwritten
digits\cite{r:kaiser20,r:niazi24}.
Here we show that p-bits can learn and classify a grayscale image represented as a probability distribution over their joint
states: $n$ p-bits address its $2^n$ pixels, whose gray levels set the probabilities.
A polymer probabilistic
computer\cite{r:wanfou26} with eight p-bits learned this distribution in situ, with no unit clamped, and classified the image by the
learned biases and couplings. On handwritten digits, learning the couplings together with the biases increased the
fraction of correctly classified test images from more than one half to nearly three quarters. In simulations, a resolution
of $128\times128$ pixels needed 14 p-bits without loss of accuracy, and ten p-bits with several prototypes per class
classified handwritten digits as accurately as a network of thousands of p-bits\cite{r:niazi24}.
A round requires one sweep of the p-bits, whatever the number of pixels.
The scheme applies to any data given as a distribution over the joint states of the p-bits.
\end{abstract}

\maketitle

Probabilistic bits (p-bits) are stochastic binary units whose probability of being in state 1 is a logistic
function of their input\cite{r:camsari17prx}. Coupled through programmable weights, they form the Boltzmann machines
of neural network theory\cite{r:hopfield82,r:ackley85} and sample the Boltzmann distribution defined by their biases
and couplings\cite{r:geman84,r:camsari17prx}. Networks of physical p-bits have factorized
integers\cite{r:borders19} and solved combinatorial problems\cite{r:si24,r:li26ne,r:yang26}, and networks of stochastic magnetic
tunnel junctions have learned target distributions in situ, with the Boltzmann machine learning rule applied to the
hardware itself\cite{r:kaiser22}. A polymer probabilistic computer, built from memristor
p-bits\cite{r:foulger25apr,r:foukos26apr}, has estimated the posterior distribution of a chemical-identification
task by sampling\cite{r:wanfou26}.

P-bits have been used to learn images in conventional Boltzmann machine architectures\cite{r:hinton06,r:larochelle08}. There each pixel is a visible unit, an image is one configuration of the visible
units, and one machine with hidden and label units learns the distribution of all training images
together. Learning alternates between a phase with a training image clamped and a phase in which the machine runs freely, and a
test image is classified by the posterior distribution of the label units given its pixels. A network of digital p-bits
learned the handwritten digits of MNIST in this way, with one p-bit for each of the 784 pixels\cite{r:niazi24}, and
simulated p-bits learned small digits with one p-bit per pixel\cite{r:kaiser20}. The number of
p-bits thus grows with the number of pixels.

\begin{figure*}
\makebox[\textwidth][c]{\includegraphics{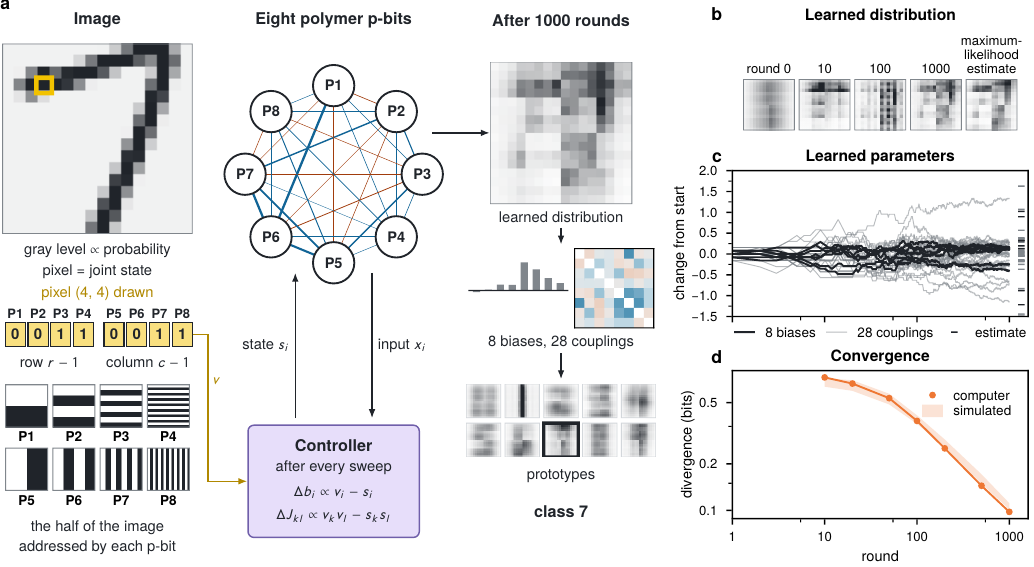}}
\caption{\textbf{An image learned as a probability distribution over the joint
states of eight polymer p-bits.}
\textbf{a},~The image, an example chosen for clarity, is a target distribution
over the 256 joint states: pixel $(r,c)$ is the state with the bits of $r-1$
(P1--P4) and $c-1$ (P5--P8) in binary, with a probability proportional to its
gray level, Eq.~(\ref{eq:Q}). Each p-bit addresses one half of the image (lower
left, black: the pixels for which its bit is 1). The controller draws one pixel
per round (yellow, its address $v$), the polymer p-bits make one sweep at the
inputs of Eq.~(\ref{eq:conditional}), and the biases and couplings change by
Eq.~(\ref{eq:rule}). After 1000 rounds the learned distribution,
Eq.~(\ref{eq:model}), approximates the image, and its 8 biases (bars) and 28
couplings (lines on the ring and matrix, width proportional to $|J_{kl}|$, red
positive, blue negative) represent the image. The image is assigned to the class
of the nearest prototype (framed) in the Kullback--Leibler divergence,
Eq.~(\ref{eq:freeenergy}).
\textbf{b},~Learned distribution for the image of \textbf{a}, measured on the
polymer probabilistic computer after 0 to 1000 rounds with learned couplings,
and the distribution of its maximum-likelihood estimate, computed exactly by
summing over the 256 states. All distributions in this paper, the images
included, are drawn on a common gray scale, from white at probability 0 to black
at four times the uniform probability or greater, where the uniform probability
is 1/256 for eight p-bits.
\textbf{c},~The changes of the 8 biases (black) and 28 couplings (gray) measured
on the computer from their start, the average maximum-likelihood estimate for
the training images, during the run with learned couplings of \textbf{b}, and
those to their maximum-likelihood estimates (ticks at the right).
\textbf{d},~Median divergence $\kl{P_{\hat\theta}}{P_\theta}$ of the
distribution of the maximum-likelihood estimate from the learned distribution,
in bits, over the 100 images run on the computer with learned couplings (line,
computer), and its range in 20 simulated runs with ideal p-bits
(band, simulated).}
\label{fig:scheme}
\end{figure*}

Here we use a different arrangement. A pixel is a \emph{joint state} of the p-bits, an image is a probability
distribution over the joint states, and $n$ p-bits address $2^n$ pixels (Fig.~\ref{fig:scheme}a). The same binary encoding of the pixel locations is used to load images into
qubits\cite{r:iaconis23,r:gharibyan26}. For the p-bits, the image is a \emph{target distribution}, which they learn by
the Boltzmann machine learning rule\cite{r:ackley85}, with a pixel drawn from the image in place of the clamped data.
There are no hidden or label units, so that no posterior distribution of the labels is sampled: the p-bits run freely, without clamping any unit during learning or classification. Pixel values have also been used as the probabilities of
the basis states of the visible spins of a quantum Born machine, trained in simulation as a generative model of the
average image of each MNIST digit\cite{r:zhong24}. These probabilities, however, are those of one quantum state of all
its spins, reached by the unitary dynamics of the interacting system. The p-bits keep their states, biases and couplings separate, and the image is imposed as the
target distribution, which determines the biases and couplings uniquely, as the minimum of a strictly convex divergence
(Supplementary Note~1). The parameters learned for an image are its
\emph{representation}, and the image is classified by comparing its representation with those of training images. In
the same way, textures, speech recordings, brain activity and images have been classified by the parameters of models
fitted to each of them\cite{r:chellappa85,r:campbell06,r:brodersen11,r:dupont22}, and images also from fitted
quantum circuits\cite{r:placidi26}, but, to our knowledge, not from the parameters learned by physical
stochastic units.

We implemented the learning rule on a polymer probabilistic computer with eight p-bits and tested it on handwritten
digits\cite{r:hull94}. Eight learned biases classified more than one half of the test images, and the 36 parameters
learned with the couplings classified nearly three quarters. With several prototypes per class, the parameters learned on the
computer correctly classified 83 of 100 MNIST test images reduced to $16\times16$ pixels. In simulations, digits of $128\times128$
pixels were learned by 14 p-bits with the same accuracy as at lower resolution, and ten p-bits with several prototypes
per class classified as many MNIST test images as a network of 4264 p-bits\cite{r:niazi24}. The key message is that $n$ physical p-bits can learn an
image of $2^n$ pixels, not pixel by pixel but as a probability distribution over their joint states, and that the couplings
learned with the biases make this representation informative enough to classify handwritten digits.

\section*{Results}

\subsection*{Images as probability distributions}

The joint state of eight p-bits is $s=(s_1,\ldots,s_8)$ with $s_i\in\{0,1\}$. Pixel $(r,c)$ of an image of
$16\times16$ pixels, $r,c=1,\ldots,16$, is the state in which the bits $s_1\ldots s_4$ are the binary digits of $r-1$
and the bits $s_5\ldots s_8$ those of $c-1$, the highest digit first. With the gray level $g(s)\in[0,1]$ of the
pixel of state $s$, the image defines the target distribution
\begin{equation}
Q(s)=\frac{g(s)+g_0}{\sum_{s'}\left[g(s')+g_0\right]},
\label{eq:Q}
\end{equation}
where the constant $g_0=0.05$ gives all states a probability above zero. Each bit divides the image into two halves
(Fig.~\ref{fig:scheme}a). The marginal
$m_i=\sum_sQ(s)\,s_i$ is therefore the fraction of the gray in the half of the image addressed by bit $i$, and the
pair frequency $M_{kl}=\sum_sQ(s)\,s_ks_l$ the fraction in the quarter addressed by bits $k$ and $l$.

The controller updates the p-bits one after another. As in a Boltzmann machine\cite{r:ackley85,r:camsari17prx},
p-bit $i$ takes the state 1 with probability
\begin{equation}
P(s_i=1\mid s_j,\,j\neq i)=\frac{1}{1+e^{-x_i}},\qquad x_i=b_i+\sum_{j\neq i}J_{ij}s_j,
\label{eq:conditional}
\end{equation}
with biases $b_i$ and symmetric couplings $J_{ij}=J_{ji}$ at unit inverse temperature. The stationary distribution of
these updates is the Boltzmann distribution\cite{r:geman84}
\begin{equation}
P_\theta(s)=\frac{1}{Z(\theta)}\exp\Bigl(\sum_ib_is_i+\sum_{k<l}J_{kl}s_ks_l\Bigr),
\label{eq:model}
\end{equation}
where $\theta=(b,J)$ denotes the 8 biases and 28 couplings and $Z(\theta)$ normalizes the sum over the 256 states.
With the vector $\phi(s)=(s_1,\ldots,s_8,s_1s_2,\ldots,s_7s_8)$ of the 8 bits and the 28 pair products of the state, the
exponent is $\theta\cdot\phi(s)$.

The controller learns $\theta$ for each image (Fig.~\ref{fig:scheme}a). In round $t$ it draws one pixel with
probability $Q(s)$, and the bits of its address form the vector $v$. The p-bits make one sweep, and the controller
updates
\begin{equation}
b_i\leftarrow b_i+\eta_t\,(v_i-s_i),\qquad J_{kl}\leftarrow J_{kl}+\eta'_t\,(v_kv_l-s_ks_l),
\label{eq:rule}
\end{equation}
with decreasing steps $\eta_t$ and $\eta'_t$ (Methods). Equation~(\ref{eq:rule}) is the learning rule of
Boltzmann machines without hidden units\cite{r:ackley85}, with the drawn pixel in place of the clamped data.
It also solves by stochastic approximation the inverse Ising
problem\cite{r:younes88,r:nguyen17}, the reconstruction of biases (fields) and
couplings from magnetizations and correlations, as inverse Monte Carlo does for
interaction potentials\cite{r:lyubartsev95}.
The mean
change is zero when the p-bits match the marginals and the pair frequencies of the image,
\begin{equation}
\aver[\theta]{s_i}=m_i,\qquad \aver[\theta]{s_ks_l}=M_{kl},
\label{eq:moments}
\end{equation}
where $\aver[\theta]{\cdot}$ denotes the expectation with respect to $P_\theta$. Equation~(\ref{eq:moments}) is the
condition for the minimum over $\theta$ of the Kullback--Leibler divergence $\kl{Q}{P_\theta}$, which is unique
(Supplementary Note~1). The minimum, $\hat\theta$, maximizes the mean log-likelihood $\sum_sQ(s)\ln P_\theta(s)$ of the
image and is the maximum-likelihood estimate of the parameters. Its distribution reproduces the marginals and pair
frequencies of the image, not the image itself (Fig.~\ref{fig:scheme}b).

The marginals and pair frequencies are linear combinations of the Walsh--Hadamard coefficients of the image up to
second order over the address bits, and determine them (Supplementary Note~1). They are the projections of the image
onto the binary patterns of the halves addressed by single bits and of the quarters addressed by pairs of bits, patterns
of the kind with which a single-pixel camera records an image, one pattern at a time\cite{r:edgar19}.
The distribution of the maximum-likelihood estimate has the largest entropy among all distributions with the same marginals and pair frequencies as the image\cite{r:jaynes57}, and the Walsh–Hadamard coefficients of higher order do not change the estimate.
The representation thus contains the image up to second order, its half and
quarter ink fractions, and nothing finer: a limit set by the pairwise couplings.
At zero coupling only the eight conditions on the marginals, the
first order, remain, and the learned distribution
is the product of these marginals (Supplementary Note~1).

To classify an image, we compare its learned distribution, Eq.~(\ref{eq:model}) at the parameters learned for the
image, with the prototype of each class $y$. The prototype is the distribution $P_{\theta_y}$ at the average
$\theta_y$ of the maximum-likelihood estimates for the training images of the class. The image is assigned to the class of the prototype with the smallest Kullback--Leibler
divergence from the learned distribution,
\begin{equation}
\kl{P_{\theta_y}}{P_\theta}=\ln Z(\theta)-\theta\cdot\aver[\theta_y]{\phi}-H(P_{\theta_y}),
\label{eq:freeenergy}
\end{equation}
where $H$ is the Shannon entropy in nats. Since $\ln Z(\theta)$ depends on the image but not on the class, the readout requires only
the learned parameters and the moments and entropies of the prototypes, which are computed once. It uses the
divergence that the learning rule minimizes, with the prototype in place of the image.

\subsection*{Learning on the probabilistic computer}

The learning rule of Eq.~(\ref{eq:rule}) was implemented on a polymer probabilistic computer with eight p-bits (Methods).
Each p-bit is a cell with a polymer memristor, and the comparator state of the cell becomes the stored state $s_i$, while
the controller computes the inputs $x_i$, updates the biases and couplings, and assigns the class
(Fig.~\ref{fig:scheme}a). A sweep of the eight p-bits required 0.22\,s. The parameters of all images started from
the same point, the average maximum-likelihood estimate for the training images (Methods).

Figure~\ref{fig:scheme}b shows the learned distribution during the run of one image with learned couplings. It
approaches the shape of the digit within a few hundred rounds. The p-bits followed the logistic
response of Eq.~(\ref{eq:conditional}) within two percentage points at all inputs (Methods).
The learned distribution approached that of the maximum-likelihood estimate, and after 1000 rounds it was closer than in any simulated run (Fig.~\ref{fig:scheme}d). The parameters, however, need not reach their estimates, since some combinations of them hardly change the distribution (Fig.~\ref{fig:scheme}c).

\begin{figure*}
\makebox[\textwidth][c]{\includegraphics{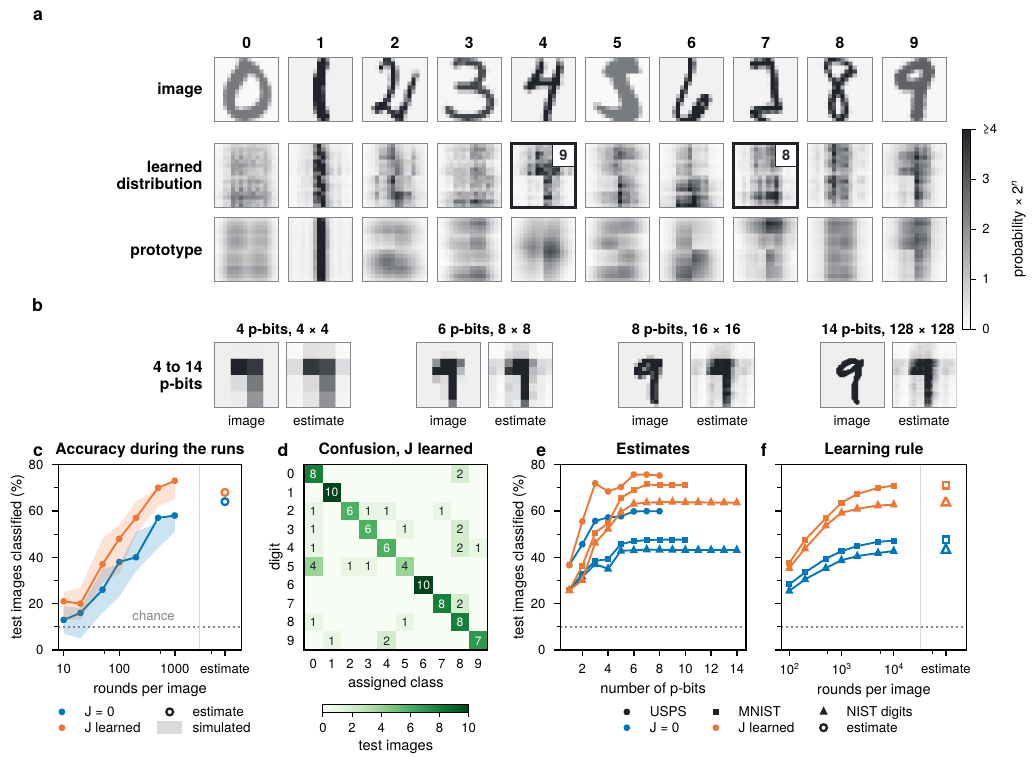}}
\caption{\textbf{Handwritten digits on the polymer probabilistic computer and larger images in simulations.}
\textbf{a}, The first test image of each digit in the runs, its learned distribution measured on the computer after
1000 rounds with learned couplings, and the prototype of the digit, the distribution at the average of the
maximum-likelihood estimates for its training images, computed exactly. Thick frames mark misclassified images,
with the assigned class in the corner.
\textbf{b}, A handwritten 9 of NIST Special Database~19, an example chosen for clarity, coarse-grained into $2^n$ blocks
for $n$ p-bits (image), and the distribution of its maximum-likelihood estimate with learned couplings, computed
exactly (estimate). All distributions are drawn relative to the uniform probability $2^{-n}$, with $n=8$ in
\textbf{a}.
\textbf{c}, Fraction of the 100 test images classified correctly on the computer after 10 to 1000 rounds at zero
coupling ($J=0$) and with learned couplings ($J$ learned) (markers), the range of 20 simulated runs with ideal p-bits (bands, simulated), and the maximum-likelihood estimates for the same images, computed exactly (open
circles, estimate).
\textbf{d}, Number of test images of each digit assigned to each class by the computer after 1000 rounds with learned
couplings.
\textbf{e}, Fraction of the test images classified correctly by the maximum-likelihood estimates, computed exactly,
against the number of p-bits, for USPS ($16\times16$ pixels at 8 p-bits), MNIST ($32\times32$ at 10) and the NIST
digits ($128\times128$ at 14). With fewer p-bits the image is coarse-grained as in \textbf{b}.
\textbf{f}, Fraction of the MNIST and NIST test images classified correctly by the learning rule simulated with ideal
p-bits at full resolution after 100 to 10\,000 rounds, and by the maximum-likelihood estimates, computed exactly (open
markers). The dotted lines mark chance, 10\%.}
\label{fig:digits}
\end{figure*}

\subsection*{Handwritten digits}

We tested the computer on 100 test images of the USPS handwritten digits\cite{r:hull94,r:hastie09}, ten per
digit, with 1000 rounds per image. The steps and the initial parameters were chosen on other test images (Methods). The same
images and draws were also run at zero coupling, as a control.

The computer classified 73\% of the 100 test images, against 58\% at zero coupling (Fig.~\ref{fig:digits}c), where
chance is 10\%. With learned couplings the maximum-likelihood estimates for the same images classify slightly fewer,
and in both cases the hardware classified at least as many images as simulated runs with ideal p-bits (Fig.~\ref{fig:digits}c).
When initialized with uncoupled, unbiased p-bits, the computer classified 64\% of the same images after 1000 rounds, as the
simulations predicted. With
learned couplings the prototypes show the bar of the 1 and the coarse shape of the other digits
(Fig.~\ref{fig:digits}a). The digit 5 was classified least often
(Fig.~\ref{fig:digits}d). On all 2007 test images, the maximum-likelihood
estimates classify 75\%, against 60\% at zero coupling.

\subsection*{Larger images}

Since $n$ p-bits address $2^n$ pixels, the number of p-bits grows with the logarithm of the number of pixels. We
simulated the learning of larger images with ideal p-bits (Methods). The MNIST digits\cite{r:lecun98}, extended to
$32\times32$ pixels, require ten p-bits, and the handwritten digits of NIST Special Database~19\cite{r:grother16}, in
a frame of $128\times128$ pixels, require 14 p-bits, where one p-bit per pixel would require 16\,384
(Fig.~\ref{fig:digits}b). On both sets, learned couplings raised the fraction of test images
classified correctly by more than 20 percentage points over zero coupling (Fig.~\ref{fig:digits}e). With
14 p-bits and the steps chosen for USPS, the learning rule of Eq.~(\ref{eq:rule}) classified 59\% of the NIST test
images after 1000 rounds, against 64\% for the maximum-likelihood estimates (Fig.~\ref{fig:digits}f). With $n'<n$ p-bits, which learn the image coarse-grained into $2^{n'}$ blocks of pixels (Fig.~\ref{fig:digits}b, Methods), the fraction of test images
classified correctly increased up to six or seven p-bits and then remained the same up to the full resolution on
both sets (Fig.~\ref{fig:digits}e).

The readout, and not the number of p-bits, limited the accuracy. We obtained several prototypes per class by
clustering the estimates for the training images of each class with the divergence of
Eq.~(\ref{eq:freeenergy})\cite{r:banerjee05}, and chose their number on validation images (Methods). With them, ten
p-bits classified 91\% of the MNIST test images by the maximum-likelihood estimates, and 85\% by the learning rule
after 10\,000 rounds. After 1000 rounds the learning rule classified 72\%, since the learned parameters were then
still too far from their estimates for this readout. A
deep Boltzmann machine of 4264 p-bits reached 90\% on the same test images\cite{r:niazi24}, with about as many
parameters as the 50 prototypes per class store.

The same readout worked on the polymer probabilistic computer. Its eight p-bits
learned 100 MNIST test images, ten per digit, reduced to $16\times16$ pixels to
fit their 256 joint states, in 2000 rounds each. The computer classified 83\% of
them with 50 prototypes per class and 71\% with one prototype per class, within
the ranges of the simulated runs with ideal p-bits (Methods).

\section*{Discussion}

We have read an image as a probability distribution over the joint states of eight p-bits, learned it in situ on a
polymer probabilistic computer by the Boltzmann machine learning rule, and classified it by the learned parameters.
The p-bits sample the distribution of the current parameters, while the controller draws the pixels, computes the
inputs, updates the parameters and compares the learned distribution with the prototypes. At zero coupling the
learned biases are
the log-odds of the marginals. Counting how often each address bit is 1 in the drawn pixels would yield them as well.
With learned couplings the
parameters solve Eq.~(\ref{eq:moments}), which requires sums over all joint states or samples of them. For eight p-bits the controller could compute the solution of Eq.~(\ref{eq:moments}) and
the moments and entropies of the prototypes by summing over the 256 states, and our runs thus demonstrate the
computation rather than a gain in speed. For $n$ p-bits the sums have $2^n$ terms, and the p-bits provide samples
instead. The samples yield the moments of the prototypes, and their entropies require $\ln Z(\theta_y)$, which follows,
once per prototype, from samples at inverse temperatures between 0 and 1 by thermodynamic integration.

The cost of a round, one sweep of the p-bits and one drawn pixel (Methods), depends on the number of pixels only
through its binary logarithm, the number of p-bits. Equation~(\ref{eq:rule}) contains no property specific to images, and a histogram
over $2^n$ bins or a stream of events labeled by binary addresses can be learned in the same way. In the address-event representation of neuromorphic sensors, each event
is sent as the binary address of the pixel or neuron that produced it\cite{r:boahen00}, and frames can be converted into
such events at rates that follow their intensities\cite{r:perez13}. These events would be the drawn pixels of
Eq.~(\ref{eq:rule}), without any processing of the image.

The representation of an image is small, 8 or 36 numbers for 256 pixels, and its readout is fixed. On MNIST, the
91\% reached by ten p-bits with 50 prototypes per class lies between a linear classifier on the pixels, 88\%, and nearest
neighbors, 95\%, while convolutional neural networks classify more than 99\% of the test images\cite{r:lecun98}.
Because the divergence is strictly convex in the biases and couplings (Supplementary Note~1), the learning approaches
the same unique minimum from any start, uncoupled and unbiased p-bits included, whereas networks with hidden units
depend on their initialization\cite{r:hinton12}. Hidden p-bits coupled to the
address p-bits would make the representation depend on more than the pair frequencies of the
image\cite{r:ackley85}.

\section*{Methods}

\subsection*{Polymer probabilistic computer}

We used a polymer probabilistic computer with eight p-bits, built using the same architecture as the four-p-bit computer of an
earlier study\cite{r:wanfou26}. Each p-bit contains a polymer memristor\cite{r:foukos26acs} in a voltage divider with a 1\,M$\Omega$ load resistor and a supply voltage of 2.0\,V. The fluctuating midpoint voltage of the divider is compared with a
reference voltage set by the controller. The eight dividers were supplied by the eight source-measure units of two Hewlett-Packard 4145A
semiconductor parameter analyzers. Each p-bit was read and set by their own dedicated Teensy microcontroller with 16-bit
analog-to-digital and digital-to-analog converters. The
controller on a personal computer holds the stored
states, calculates the input $x_i$ of Eq.~(\ref{eq:conditional}), converts it into a comparator offset with the
midpoint and slope that it tracks for each cell, and stores the comparator state as $s_i$. It updates the eight
p-bits one after another, once per round.

\subsection*{Image runs}

Each run processed ten images. The parameters of all images started at the average maximum-likelihood estimate for
the training images, computed at zero coupling for the runs at zero coupling, and the p-bits started in the state $00000000$. Starting values taken from the training
data are common: the visible biases of restricted Boltzmann machines start at the log-odds of the training
data\cite{r:hinton12,r:niazi24}. The model of a single speech recording starts from a universal background model of
all recordings, which keeps the weight of a fixed number of observations in the adapted model\cite{r:reynolds00,r:campbell06}.
Here the start is the same for all images and thus carries no information on its class, and the steps below give it
the weight of 50 observations. In round $t$ the eight p-bits were updated
once, and the biases and couplings changed by Eq.~(\ref{eq:rule}) with the address $v$ of the pixel drawn for that
round and the steps $\eta_t=4/(t+50)$ and $\eta'_t=8/(t+50)$. At zero coupling only the biases changed. Ten further runs with learned couplings started from zero biases and
couplings, with the same images, draws and steps. The pixel addresses were drawn from $Q(s)$ with a fixed seed
before the runs. A controller can draw them during the runs by choosing pixels at random and accepting each with
probability $[g(s)+g_0]/(1+g_0)$, which requires a median of about four trials for a USPS digit. With one sample per round and the p-bits running on between the updates,
Eq.~(\ref{eq:rule}) is the stochastic approximation known as persistent contrastive divergence\cite{r:tieleman08}, and
its steps satisfy the Robbins--Monro conditions\cite{r:robbins51}, $\sum_t\eta_t=\infty$ and
$\sum_t\eta_t^2<\infty$. The factor 4 of $\eta_t$ is the inverse
of the variance of a p-bit at $P(s_i=1)=1/2$, the step of Newton's method for one bias. To first order in the distance
of a bias from its maximum-likelihood estimate at $P(s_i=1)=1/2$, this distance then decreases on average by the factor
$50/(t+50)$ in $t$ rounds, as for a running average in which the initial value counts as 50 observations. The initial
parameters thus keep a weight of about 5\% after 1000 rounds, and the first steps of the biases stay
below 0.1. The initial parameters, zero or the average maximum-likelihood estimate for the training images, and the factors,
4 or 8 for the biases and 4, 8 or 16 for the couplings, were chosen by the accuracy of simulated runs with ideal p-bits
on 1000 USPS test images that were not run on the hardware.  The runs on MNIST, with learned
couplings, used ten test images per digit drawn at random, the steps of the USPS runs and 2000 rounds per image.
The controller records the input and the state of the cells at all updates, from which, with the stored draws, the
biases and couplings of all rounds follow. The response of the p-bits was measured by binning the updates of the
USPS runs by their input $x$ in bins of width 0.5 and comparing, in the bins with at least 50 updates, the fraction of
updates in state 1 with the average of $1/(1+e^{-x})$ over the same updates. The convergence of the runs is measured by
$\kl{P_{\hat\theta}}{P_\theta}$, the part of $\kl{Q}{P_\theta}$ that further rounds can remove, since
$\kl{Q}{P_\theta}=\kl{Q}{P_{\hat\theta}}+\kl{P_{\hat\theta}}{P_\theta}$ by Eq.~(\ref{eq:moments}).

\subsection*{Estimates and prototypes}

The maximum-likelihood estimate for an image is the solution of Eq.~(\ref{eq:moments}). We computed it by Newton steps on
$\theta$, with the covariance matrix of $\phi$ under $P_\theta$ and sums over the 256 states. The parameters of a prototype are the average of
the maximum-likelihood estimates for the training images of its class. Since the divergence of
Eq.~(\ref{eq:freeenergy}) is the Bregman divergence of $\ln Z$ between $\theta$ and $\theta_y$, this average minimizes the
sum of the divergences of the prototype from the distributions of the estimates\cite{r:banerjee05}.

Several prototypes per class\cite{r:hastie09} were obtained by dividing the maximum-likelihood estimates for the
training images of a class into clusters, one per prototype. The parameters of each prototype were the average of
the estimates in its cluster. The clusters were found by Bregman hard clustering\cite{r:banerjee05}, the K-means
algorithm with the divergence of Eq.~(\ref{eq:freeenergy}) in place of the squared Euclidean distance. The
prototypes started at estimates drawn at random from the class. Each estimate was then assigned to the prototype
with the smallest divergence, and the parameters of each prototype were replaced by the average of the estimates
assigned to it. The two steps were repeated until no assignment changed, for at most 50 iterations.
A test image was
assigned to the class of the
prototype with the smallest divergence. The number of prototypes per class, 1, 2, 5, 10, 20 or 50, was chosen by the
accuracy on a fifth of the training images, held out from the clustering, and was 50 for MNIST.

\subsection*{Image sets}

USPS\cite{r:hull94} was used as distributed with \emph{The Elements of Statistical Learning}\cite{r:hastie09}, with 7291 training and 2007 test images
of $16\times16$ pixels, with gray levels between $-1$ and 1 mapped linearly onto $g\in[0,1]$. The 60\,000 training
and 10\,000 test images of MNIST\cite{r:lecun98}, of $28\times28$ pixels, were reduced to $16\times16$ pixels by area
averaging for the hardware runs and extended to $32\times32$ pixels with background pixels, as in its original study,
for the simulations of larger images. The handwritten digits of NIST Special Database~19 (second
edition)\cite{r:grother16} are binary images of $128\times128$ pixels. We drew at random as many images as in MNIST, 6000
training images per digit from the partitions suggested for training, written by Census Bureau employees, and 1000 test images
per digit from the partition designated for testing, written by high-school students. Each digit was normalized as
for MNIST\cite{r:lecun98}: its bounding box was scaled by area averaging, with the aspect ratio kept, to fit a square
of 20/28 of the frame, and the image was shifted so that the center of mass of the gray lay at the center of the
frame.

\subsection*{Simulations of larger images}

The learning of larger images was simulated for all test images with ideal p-bits, which take the state 1 with the
probability of Eq.~(\ref{eq:conditional}). The simulations started from zero biases and couplings, with the steps of the USPS runs and up to
10\,000 rounds. The first $n/2$ of the $n$ p-bits give the row of a pixel and the others its column, in binary.
With $n'<n$ p-bits, the p-bits learn the marginal distribution of the first bits of the row and of the column, $n'$
in all, with the extra bit for the rows when $n'$ is odd. This distribution is the image coarse-grained into $2^{n'}$ blocks. The
probability of a block is the sum of those of its pixels,
and the marginals and pair frequencies of these $n'$ bits therefore equal those of the full image. Four p-bits, for example, learn the 256 pixels of a USPS digit as 16 blocks of $4\times4$ pixels.

The maximum-likelihood estimates and the prototypes were computed as for USPS, with sums over the $2^{n'}$ joint states.

\subsection*{Simulated runs}

Each run on the computer was repeated 20 times in simulation with ideal p-bits and the stored draws of the run. The 20 runs differ only in the random states of the p-bits.

\subsection*{Use of a large language model}

Claude (Anthropic) was used to verify and write code for the simulations, the data analysis and the figures, under
the direction of the authors, who checked all output and take full responsibility for the content.

\subsection*{Data availability}

The records of all hardware runs presented here, the results of the simulations and the data behind the figures
will be deposited in Zenodo on publication. The image sets are publicly
available\cite{r:hastie09,r:lecun98,r:grother16}.

\subsection*{Code availability}

The code used to compute the maximum-likelihood estimates and the prototypes, to simulate ideal p-bits, to analyze the runs and to draw the figures will be deposited in Zenodo together with the data. The controller code is
that of ref.~\onlinecite{r:wanfou26} with the learning rule of Eq.~(\ref{eq:rule}) added.

\bibliographystyle{naturemag}
\bibliography{references}

\section*{Acknowledgements}

This work was supported by the Gregg-Graniteville Foundation, the Czech Science Foundation (project No.~24-10384S)
and the Ministry of Education, Youth and Sports of the Czech Republic (MEYS, project Inter-Excellence
No.~LUAUS26281).

\section*{Author contributions}

Y.B. synthesized the polymer. T.W. fabricated the devices, built the probabilistic computer, wrote its control code and
operated it. L.K. developed the theory and the image tasks and analyzed the runs. S.H.F. conceived the polymer p-bits and
directed the construction and testing of the computer. All authors wrote the manuscript.

\section*{Competing interests}

S.H.F., T.W. and Y.B. are inventors on a provisional patent application related to this work, filed by the Clemson
University Research Foundation. The authors declare no other competing interests.

\section*{Additional information}

Correspondence and requests for materials should be addressed
to L.K. or S.H.F.

\clearpage
\appendix
\section*{Supplementary Information}

\section*{Supplementary Note 1: The minimum of the divergence}

This note derives Eq.~(\ref{eq:moments}) and the consequences used in the text.

\emph{Moments.} With the vector $\phi(s)$ of the 8 bits and the 28 pair products, Eq.~(\ref{eq:model}) reads
$\ln P_\theta(s)=\theta\cdot\phi(s)-\ln Z(\theta)$. Hence
\begin{equation}
\kl{Q}{P_\theta}=\sum_sQ(s)\ln Q(s)-\theta\cdot\aver[Q]{\phi}+\ln Z(\theta),
\end{equation}
where $\aver[Q]{\phi}=\sum_sQ(s)\phi(s)$ contains the marginals $m_i$ and the pair frequencies $M_{kl}$ of the image.
The gradient with respect to $\theta$ is $\aver[\theta]{\phi}-\aver[Q]{\phi}$, and the Hessian is the covariance
matrix of $\phi$ under $P_\theta$, which is positive definite since the 36 components of $\phi$ and the constant are
linearly independent functions on the 256 states.
The divergence is therefore strictly convex in $\theta$, and since $Q(s)>0$ at all states, it has a unique minimum\cite{r:nguyen17}, the solution of Eq.~(\ref{eq:moments}).
With $v$ drawn from $Q$ and $s$ from $P_\theta$, the mean change of Eq.~(\ref{eq:rule}) is minus the gradient multiplied by the steps, and it therefore vanishes only at the minimum.

\emph{Zero coupling.} With $J=0$ the input of p-bit $i$ is $b_i$, and by Eq.~(\ref{eq:conditional}) the first condition of Eq.~(\ref{eq:moments}) reads $1/(1+e^{-b_i})=m_i$. Its only solution is $b_i=\ln[m_i/(1-m_i)]$, and the learned distribution is then the product of the marginals, $P_\theta(s)=\prod_im_i^{s_i}(1-m_i)^{1-s_i}$.

\emph{Walsh--Hadamard coefficients.} With $\sigma_i=1-2s_i\in\{1,-1\}$, the Walsh--Hadamard coefficients of the image up to second order are $\sum_sQ(s)\sigma_i=1-2m_i$ and $\sum_sQ(s)\sigma_k\sigma_l=1-2m_k-2m_l+4M_{kl}$. Conversely, the marginals and pair frequencies follow from these coefficients. Two images with the same coefficients up to second order therefore have the same marginals and pair frequencies, and by Eq.~(\ref{eq:moments}) the same maximum-likelihood estimate.

\emph{Maximum entropy.} By Eq.~(\ref{eq:moments}), the distribution of the estimate has the marginals and pair frequencies of the image. Since it has the form of Eq.~(\ref{eq:model}), it has the largest entropy among all distributions with these marginals and pair frequencies\cite{r:jaynes57}.

\end{document}